\documentclass[a4paper,nolineno]{socg-lipics-v2021}
\usepackage{mathtools}
\usepackage{cite}
\usepackage{float}
\usepackage{graphicx}
\usepackage[table]{xcolor}
\nolinenumbers

\graphicspath{ {./images/} }

\newcommand{\arcsinh}{\operatorname{arcsinh}}
\newcommand{\arccosh}{\operatorname{arccosh}}

\newcommand{\bdOmega}{\partial \kern+1pt \Omega}

\newcommand{\SP}{\kern+1pt}
\newcommand{\revFunk}[1]{{}^r \kern-1pt F_{#1}}

\usepackage[ruled]{algorithm2e}

\usepackage{xcolor}

\newcommand {\R}   {\mathbb R}

\newcommand {\C}   {\mathbb C}
\newcommand {\HH}   {\mathbb H}
 
\newcommand {\surf}   {\mathcal S}
\DeclareMathOperator{\tr}{tr}
\DeclareMathOperator{\trace}{trace}

\title{Generation of Rational Hyperbolic Surfaces}
\titlerunning{\small  Generation of Rational Hyperbolic Surfaces}

\author{Vincent Despré}{Institut universitaire de France (IUF), Université de Lorraine, CNRS, LORIA, Nancy, France}{vincent.despre@loria.fr}{}{}
\author{Auguste H. Gezalyan}{Université de Lorraine, CNRS, Inria, LORIA, F-54000 Nancy, France}{octavo@umd.edu}{https://orcid.org/0000-0002-5704-312X}{}
\author{Benedikt Kolbe}{Hausdorff Center for Mathematics, University of Bonn}{bkolbe@uni-bonn.de}{https://orcid.org/0009-0005-0440-4912}{}
\author{Marc Pouget}{Université de Lorraine, CNRS, Inria, LORIA, F-54000 Nancy, France}{marc.pouget@loria.fr}{https://orcid.org/0000-0001-8085-4134}{}

\authorrunning{\small Despré, Gezalyan, Kolbe, Pouget}

\Copyright{Despré, Gezalyan, Kolbe, Pouget}

\ccsdesc[500]{Theory of computation~Computational geometry}
\keywords{Hyperbolic surfaces, Fricke polygon, random generation algorithm}

\nolinenumbers

\date{\today}

\hideLIPIcs
\funding{This work was partially supported by grant ANR-23-CE48-0017 of the French National Research Agency ANR (project Abysm) and partially supported by grant ANR-25-CE40-0416 of the French National Research Agency (project SUGAR).}

\acknowledgements{Experiments presented in this paper were carried out using Grid5000, one of the precursor infrastructures of the SLICES-FR testbed, operated by a scientific interest group including 14 major French academic institutes and Universities (see https://slices-fr.eu/). We also thank Monique Teillaud and Lo\"{\i}c Dubois for their
assistance. Portions of this paper were translated from French using artificial intelligence. Artificial intelligence was also used to translate code from python to C++, prepare graphs, search for relevant work, and to create debugging code. All output was checked by one or more of the authors.}

\begin{document}

\maketitle

\begin{abstract}
We present a practical method for generating fundamental domains of closed hyperbolic surfaces of genus $g\geq 2$ in the Poincaré disk model. Our construction is inspired by Keen's approach to canonical polygons for Fuchsian groups and uses parametrized hyperbolic generators whose translation axes have endpoints distributed around the boundary of the disk. Given a translation length range, we construct corresponding generators and obtain the vertices of a fundamental polygon by successively applying them from a given point according to the surface-group relation. The construction has both rational coordinates and matrix coefficients and is designed with exact arithmetic.

We implemented the method using the CGAL library and conducted experiments to study the influence of the translation length on the generated surfaces. The results show that while sufficiently large translation lengths are needed to obtain valid configurations, further increases in translation length have little influence on the geometric characteristics of the resulting one-vertex Delaunay triangulations. We explain that the construction densely explores a restricted, non-degenerate region of the moduli space of hyperbolic surfaces. Our approach provides a simple and effective way to generate exact geometric instances of hyperbolic surfaces for the study of triangulations and other computational geometry problems.
\end{abstract}

\section{Introduction}
This paper focuses on hyperbolic surfaces, that is, surfaces endowed with a Riemannian metric of constant negative curvature. 
Hyperbolic surfaces and their moduli spaces play a ubiquitous role in mathematics through their many relationships with other areas including  spectral geometry and geometric group theory, mathematical physics and number theory. Algorithms for surface groups are studied through the three intertwining combinatorial, topological, and metric properties, and have a rich history dating back to Dehn. Recently, there has been a push to understand hyperbolic surfaces from an algorithmic point of view in computational geometry.
The uniformization theorem of Poincaré and Koebe places them at the heart of the classification of Riemann surfaces: every simply connected Riemann surface is conformally equivalent to the sphere, the plane, or the unit disk, and hyperbolic surfaces are exactly the quotients of the disk by a discrete group of isometries \cite{de2016}.

The computational study began with the study of Delaunay triangulations on hyperbolic surfaces. 
Bogdanov, Teillaud, and Vegter showed that hyperbolic Delaunay complexes and Voronoi diagrams can be computed on the Bolza surface using Bowyer's algorithm \cite{bowyer}, and this line of work led to an implementation in \textsc{CGAL} \cite{it-idtbs-17,cgal2}. 
These results established that the Delaunay problem is computationally tractable, and their strength lies precisely in their efficiency: both implementations are fast in theory and in practice, and they are the right tool for a user who needs to compute the Delaunay triangulation of millions of points on the Bolza surface. 
This comes at the cost that their scope is deliberately narrow: both rely on a hard-coded fundamental domain for the Bolza surface, so they neither extend to other surfaces nor accommodate alternative presentations of the Bolza surface itself, and they are not designed to study how hyperbolic surfaces behave as geometric objects. Recent work has also studied distances in the context of hyperbolic tilings in ~\cite{kisfaludi2025shortest}. 

The question of simplifying an arbitrary input representation into a more canonical one therefore remained open.
That step came with the flip algorithm on hyperbolic surfaces, which showed that the Euclidean flip procedure extends to closed hyperbolic surfaces and terminates~\cite{dts2020}. 
The following Dirichlet domain paper~\cite{despre:hal-04125470} then made this connection explicit: given a fundamental polygon with side pairings, it computes an explicit Dirichlet domain in polynomial time with respect to the input side lengths, and its complexity analysis relies crucially on the flip algorithm's termination bound. 
What this sequence of work also reveals, however, is a practical bottleneck: carrying out actual computations requires a supply of input surfaces, and the construction of such inputs with controlled arithmetic complexity remains an open problem.

A concrete step toward producing inputs was taken by Aigon-Dupuy et al. who studied the set of genus-two surfaces through hyperbolic octagons and gave an explicit parameterization of such surfaces by tuples of points in the disk \cite{ab-2005}. 
This parameterization underlies the generator used in recent experimental work, which samples a dense subset of genus-two surfaces described by rational coordinates \cite{ddkt-2022}. 
Yet the very use of this generator brings the deeper question into focus. 
As Despré et al. observe~\cite[Section 5]{esa2025}, in an experimental study of $\varepsilon$-nets on hyperbolic surfaces of genus 2, it is very hard to sample the set of hyperbolic surfaces with a satisfactory distribution in practice, and the surfaces reachable by exact computations remain confined to genus two. 

We propose a generation method inspired by Keen's construction of canonical fundamental polygons for Fuchsian groups \cite{1966Keen}. 
We first parameterize the fundamental group using Fricke coordinates, and then obtain a fundamental polygon from the resulting representation. 
Concretely, the input parameters are the translation lengths of the generators, while the endpoints of their translation axes are chosen on the boundary of the Poincaré disk model of \(\mathbb{H}^2\). 
This yields a systematic family of hyperbolic transformations whose combinatorics is read off from the standard presentation of the surface group; a point at the intersection of two translation axes then serves as the initial vertex, and applying the generators in the order prescribed by the defining relation produces the vertices and sides of a candidate fundamental polygon. 
Two features matter for our purposes. 
First, working in Fricke coordinates yields rational coordinates for the polygon provided the matrices are not normalized: it avoids exclusive reliance on floating-point approximations and makes the resulting surfaces suitable inputs for algorithms based on exact predicates and constructions. 
Second, the construction is driven by the translation lengths of the generators, so that the geometry of the generated surface is controlled directly by parameters with a clear geometric meaning, rather than by an opaque choice of polygon coordinates.

The construction above parameterizes not surfaces but marked surfaces, i.e.\ surfaces together with a fixed identification of their fundamental group with a reference presentation. 
The space of such marked surfaces is the Teichm\"{u}ller space, and the distinction matters computationally: two different polygons in our construction may describe the same unmarked surface, related by a change of marking. 
Quotienting by these changes of marking yields the moduli space, the space of surfaces up to isometry. A parameterization of moduli space, rather than of Teichm\"{u}ller space, is what a generator of surfaces must produce.
To obtain such a parameterization, we need a combinatorial handle on changes of marking. 
It is well known that the flip graph of triangulations of a surface on a fixed set of points is a good approximation of the set of transformations of marking \cite{dp-gfpmcg-19,PARLIER_POURNIN_2025}. 
We claim that finding a canonical representative in the flip graph can be handled by triangulating the fundamental domains that we generate and computing the associated Delaunay triangulation. 
Indeed, a fundamental domain resulting form the Delaunay triangulation has Delaunay edges on its boundary that are known to be shorter than twice the diameter of the surface~\cite[Prop. 3]{2024DCGDespre}. 

\begin{figure}[htb]
\centering
\includegraphics[width=\textwidth]{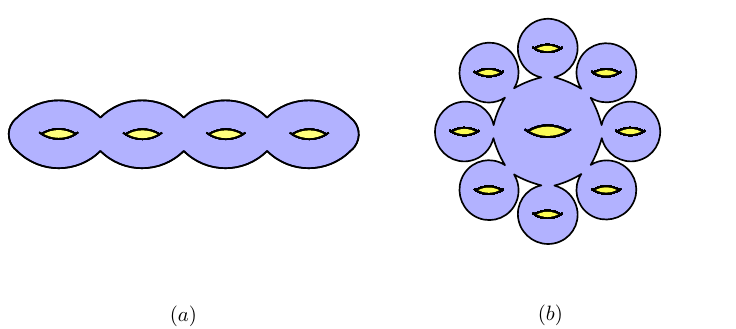}
\caption{(a) A flute hyperbolic surface and (b) a bowl hyperbolic surface.}
\label{fig:flute}
\end{figure}

Our experiments reveal a clear threshold behaviour. 
When the translation lengths of the generators are too small, the procedure often fails; the typical example is a commutator whose two translation lengths are smaller than \(2\arcsinh(1)\), which violates the collar lemma \cite{keen1974collars,b2010}. 
When the translation lengths are large, on the other hand, the construction reliably succeeds, and after the Delaunay step the resulting fundamental domains stabilize: their edge lengths concentrate in a stable interval rather than growing with the input parameters. 
This is not surprising. 
Buser and Karcher \cite[Proposition~2.1.5]{buserkarcher1981} showed that a hyperbolic surface admits a fundamental domain whose edge length is at most twice the diameter of the surface, so for surfaces with systole bounded below the diameter grows linearly in the genus in the worst case. This is attained by \emph{flute-shaped} surfaces, whose handles are strung along a long tube (Figure~\ref{fig:flute} (a)). In our experiments, the longest Delaunay edge of the generated surfaces grows roughly logarithmically in the genus for $2 \le g \le 32$. This is more consistent with \emph{bowl-shaped} surfaces, whose handles are arranged around a common center (Figure~\ref{fig:flute} (b)), rather than with flutes.

The remainder of the paper is organized as follows. 
Section~\ref{sec:prelim} recalls the geometric background needed to read the construction, then,
Section~\ref{fricke} describes the generation method itself. 
Section~\ref{sec:properties} studies the properties of the resulting sampling. 
Finally, Section~\ref{sec:implementation} discusses implementation details and
Section~\ref{sec:experiments} reports our experimental results.

This paper was translated from its original language with the help of artificial intelligence. Each line was reviewed by an author to ensure consistency. Our software is avaliable  \href{https://www.dropbox.com/scl/fi/ifvhg6hu7c8tv38qe08rz/cgalfactory.zip?rlkey=fncmt0inpwkjqjskr1j0ewnpv&st=7vqkont9&dl=0}{HERE}.

\section{Background}
\label{sec:prelim}

\subsection{Hyperbolic geometry in the plane}\label{ssec:models}

We use the Poincar\'e half-plane model.

\begin{definition}[Hyperbolic metric]
The Poincar\'e half-plane $\HH^2$ is the set of complex numbers with positive imaginary parts with the metric
\[
d_{\HH^2}(z,w) = \arccosh\left(1+\frac{|z-w|^2}{2Im(z)Im(w)}\right).
\]
\end{definition}

\begin{definition}[Hyperbolic isometries]
The orientation-preserving isometries of $\HH^2$ are the transformations $z\mapsto \frac{az+b}{cz+d}$ with $a,b,c$ and $d$ real numbers and $|a|^2-|c|^2\neq 0$.
\end{definition}

We represent such an isometry $A$ by the matrix $M_A=\begin{pmatrix} a&b\\ c&d\end{pmatrix}$; all non-zero multiples $\lambda M_A$, for $\lambda \in \C$, represent the same isometry, so we never need unit determinant. 
We use $\tr^2_A=\trace(M_A)^2/\det(M_A)$, which does not depend on the representative and is a rational function of the entries. A non-identity isometry $A$ is elliptic, parabolic or hyperbolic according as $\tr^2_A<4$, $=4$ or $>4$~\cite[Ch.~4]{beardon1983geometry}, so the type of an isometry with rational entries is decided exactly. A hyperbolic isometry $A$ fixes two points of the boundary circle, one repelling and one attracting, and translates along the geodesic between them, its \emph{axis}, by the \emph{translation length} $\ell_A=2\arccosh(|\tr_A|/2)$.

\subsection{Hyperbolic surfaces}\label{ssec:polygons}

\begin{definition}[Hyperbolic surface]
A hyperbolic surface is a closed orientable 2-dimensional manifold equipped with a Riemannian metric of constant curvature $-1$.
\end{definition}

Poincar\'e's polygon theorem~\cite[Thm.~9.8.4]{beardon1983geometry}  enables to obtain a hyperbolic surface by gluing sides of hyperbolic polygon.
Let $P\subset\HH^2$ be a compact polygon whose sides are matched in pairs, each side being mapped onto its partner, reversing the direction along the boundary, by an orientation-preserving isometry, its \emph{side pairing}. Gluing each side to its partner gives a closed orientable surface, which inherits the hyperbolic metric of $P$ away from the vertices. At a vertex, the gluing puts together the corners of $P$ that are identified with it; when the angles of the corners glued at each vertex sum to $2\pi$, the result is a closed hyperbolic surface. 

\subparagraph*{Canonical polygonal schema.}
We use a particular gluing pattern, the \emph{canonical polygonal schema}~\cite{imayoshi2012introduction}. Label the sides of a $4g$-gon in counterclockwise order $a_1\,b_1\,\bar a_1\,\bar b_1\cdots a_g\,b_g\,\bar a_g\,\bar b_g$, and pair $a_i$ with $\bar a_i$ and $b_i$ with $\bar b_i$. The gluing gives a surface $\surf$ of genus $g$, all vertices are glued to a single point $p_0$, and the condition above reduces to the $4g$ interior angles summing to $2\pi$. The sides become closed curves $\alpha_1,\beta_1,\dots,\alpha_g,\beta_g$ through $p_0$, which generate the fundamental group $\pi_1(\surf,p_0)$ with the single relation $\prod_{i=1}^{g}\alpha_i\beta_i\alpha_i^{-1}\beta_i^{-1}=1$; such curves form a \emph{canonical system of generators}.

\subparagraph*{Fuchsian groups.}
For our generation, we will begin to generate a group of isometries that defines the surface and compute a polygon from it. A \emph{Fuchsian group} is a discrete group $\Gamma$ of orientation-preserving isometries of $\HH^2$~\cite{beardon1983geometry}. According to the Poincar\'e's polygon theorem, the side pairings of a polygon $P$ as above generate such a group. The images of $P$ under $\Gamma$ then tile the plane and gluing the sides of $P$ amounts to identifying points of $\HH^2$ that differ by an element of $\Gamma$: the surface is the quotient $\surf=\HH^2/\Gamma$ and $P$ is a fundamental domain for $\surf$.

\subparagraph*{Covering maps.}
The projection $\pi:\HH^2\to\surf=\HH^2/\Gamma$ that sends a point to its class is a \emph{universal covering map}, and it is a local isometry. The elements of $\Gamma$ are its \emph{deck transformations}, the isometries $h$ of $\HH^2$ with $\pi\circ h=\pi$. Fix a lift $\tilde p_0\in\HH^2$ of the base point $p_0$. A loop based at $p_0$ lifts to a path from $\tilde p_0$ to $\gamma\,\tilde p_0$ for a unique $\gamma\in\Gamma$. This defines an isomorphism between the fundamental group $\pi_1(\surf,p_0)$ and $\Gamma$. ~\cite[Thm.~2.5]{imayoshi2012introduction}.

\subparagraph*{Canonical system of generators.}
Through this isomorphism, the curves $\alpha_1,\beta_1,\dots,\alpha_g,\beta_g$ obtained from the canonical polygonal schema correspond to $2g$ elements $A_1,B_1,\dots,A_g,B_g$ of $\Gamma$, which are the side pairings of the schema. They generate $\Gamma$, and we also call them a \emph{canonical system of generators}. They satisfy $\prod_{i=1}^{g}[A_i,B_i]=\mathrm{Id}$, with $[A,B]=ABA^{-1}B^{-1}$. They are hyperbolic, and $\ell_{A_i}$ is the length of the closed geodesic freely homotopic to $\alpha_i$. These generators depend on the choice of $\pi$, or equivalently on where $P$ is placed in the plane, but only up to conjugation. Moving $P$ by an isometry $h$ of $\HH^2$ replaces each generator $A$ by $hAh^{-1}$ and gives the same surface; changing the lift $\tilde p_0$ is the special case $h\in\Gamma$.

\subsection{The spaces of hyperbolic surfaces}\label{ssec:teich}

To say what a \emph{random} surface is, and in what sense rational surfaces are dense, we need a space of surfaces with coordinates.

\subparagraph*{Markings.}
All the surfaces built above come with additional information: the labels $a_i,b_i$ of the sides of the polygon, equivalently the curves $\alpha_i,\beta_i$ on the surface, or the generators $A_i,B_i$ of the group. This information is a \emph{marking}. Different labelings of the same surface may be genuinely different, for instance when they exchange $\alpha_1$ and $\beta_1$, and a marking keeps track of which one we chose. Formally~\cite{imayoshi2012introduction}, fix a smooth surface $S_0$ of genus $g$ with a canonical system of generators. A \emph{marked hyperbolic surface} is a pair $(\surf,m)$ with $\surf$ a hyperbolic surface and $m : S_0 \to \surf$ a diffeomorphism, which carries the canonical system of $S_0$ to one of $\surf$. Two marked surfaces $(\surf,m)$ and $(\surf',m')$ are equivalent when there is an isometry $\phi : \surf \to \surf'$ such that $\phi \circ m$ is isotopic to $m'$. Informally, they have the same shape and the same labels, up to sliding the labels continuously along the surface.

\subparagraph*{Teichmüller space.}
The equivalence classes of marked hyperbolic surfaces of genus $g$ are the points of the \emph{Teichmüller space} $\mathcal{T}_g$, which is homeomorphic to $\R^{6g-6}$~\cite{imayoshi2012introduction}. Equivalently, a Teichmüller point is a hyperbolic metric on $S_0$, considered up to pull-back by a self-diffeomorphism isotopic to the identity. Forgetting the marking gives the moduli space of hyperbolic surfaces, the quotient of $\mathcal{T}_g$ by the mapping class group~\cite{mcgv50}; our generator produces marked surfaces, that is, points of $\mathcal{T}_g$. Conjugate generators define the same marked surface, hence the same point of $\mathcal{T}_g$; this ambiguity is removed in Section~\ref{fricke}.

\subparagraph*{The mapping class group.}
The marking of a hyperbolic surface is defined relative to a fixed model surface \(S_0\), and the ambiguity in the choice of marking is measured by the self-diffeomorphisms of \(S_0\). 
The \emph{mapping class group} \(\mathrm{MCG}(S_0)\) is the group of isotopy classes of orientation-preserving diffeomorphisms of \(S_0\)~\cite{mcgv50}. 
Concretely, an element of \(\mathrm{MCG}(S_0)\) is a way of cutting \(S_0\) along curves and gluing it back differently: it permutes the labels \(a_i,b_i\) of the canonical system, and it can act nontrivially on the fundamental group while preserving the intersection form. 
Two markings \(m, m' : S_0 \to \surf\) of the same surface differ by \(m^{-1} \circ m' \in \mathrm{MCG}(S_0)\), so the mapping class group is exactly the group whose action identifies the different markings of a fixed unmarked surface.

\subparagraph*{Moduli space.}
Forgetting the marking identifies marked surfaces that differ by an element of \(\mathrm{MCG}(S_0)\), and the quotient \(\mathcal{M}_g = \mathcal{T}_g / \mathrm{MCG}(S_0)\)
is the \emph{moduli space} of hyperbolic surfaces of genus \(g\)~\cite{mcgv50}: its points are hyperbolic surfaces up to isometry, with no labels left. 
It is not a manifold, because the action of \(\mathrm{MCG}(S_0)\) on \(\mathcal{T}_g\) is properly discontinuous but not free but it is an orbifold, and it inherits the measures from \(\mathcal{T}_g\) like, for example, the Weil--Petersson measure~\cite{wolpert1985}. 

\section{Fricke polygon algorithm}
\label{fricke}

\begin{algorithm}[!ht]
  \caption{Fricke fundamental polygon}
  \label{alg:Fricke}
  \KwIn{A Genus $g\ge 2$, a translation length range $(L_{\min},L_{\max})$, a seed $s$ common for all random generations. Four precisions rational approximations.}
  \KwOut{A Fricke fundamental polygon with rational coordinates or a failure.}

  \textbf{Construct the free generators of the surface group.}

  \quad Draw $2g-2$ lengths $\ell_{A_i},\ell_{B_i}$ for $i=1..g-1$ uniformly in $(L_{\min},L_{\max})$.\\
  \quad Draw $4g-4$ distinct rational points uniformly on the upper half unit circle.\\
  \quad Map them to $\R$ with the Cayley map, sort this list and label it as:

  \quad $\omega_{A_1} < \alpha_{B_1} < \alpha_{A_1} < \omega_{B_1} < \omega_{A_2} < \dots < \omega_{B_{g-1}}.$\\
   \quad Compute rational approximations $T_{A_i}$ of $2\cosh(\ell_{A_i}/2)$
and $T_{B_i}$ of $2\cosh(\ell_{B_i}/2)$.\\
  \quad Construct the rational matrix representatives $M_{A_i}$ and $M_{B_i}$
   of $A_i$ and $B_i$ from their fixed points and $T_{A_i}$, $T_{B_i}$ with
   Equation~\eqref{eq:iso_fixed_points}.\\
   \quad \textbf{If} $[A_i,B_i]$ is not hyperbolic \textbf{then} \Return Failure.\\  
  \textbf{Compute $A_g$ and $B_g$.}

  \quad Compute $\prod_{i=1}^{g-1} [M_{A_i},M_{B_i}]$.\\
  \quad Compute the rational matrix representatives of $M_{A_g}$ and $M_{B_g}$ with Equation~\eqref{eq:AgBgDisk}.\\
\quad \textbf{If}  $\det M_{A_g} \le 0$, the axes of $A_g$ and $B_g$
do not cross, or $[A_g, B_g]$ is not hyperbolic, \textbf{then} \Return Failure.

  \textbf{Compute the Fricke polygon.}

    \quad Compute a rational approximation of the intersection point of the axes of $A_g$ and $B_g$ with Equation~\eqref{eq:startp}.\\
    \quad Compute the $4g$ vertices of the Fricke polygon $P$ according to Section~\ref{ssec:frickepolygon}.\\
    \quad \textbf{If} $P$ is not convex \textbf{then} \Return Failure.

  \Return the Fricke polygon $P$.
\end{algorithm}

Each marked surface has many groups, group generators, and polygons with matched sides representing it. Following Fricke and Klein, as presented by Keen~\cite{1966Keen} and Imayoshi and Taniguchi~\cite{imayoshi2012introduction}, we define a normalized system of generators of the Fuchsian group (Section~\ref{ssec:normalization}) and an associated Fricke polygon (Section~\ref{ssec:frickepolygon}) that uniquely define a surface in its Teichmüller space.

Algorithm~\ref{alg:Fricke} computes a Fricke polygon representing a surface of a given genus $g$. The input translation length range is used for the generation of isometries of the surface group with Equation~\eqref{eq:iso_fixed_points}. All random generators take the input seed $s$ to allow reproducibility. To keep all computation in rational arithmetic, four quantities are replaced by the simplest rational within a relative tolerance: the fixed points of the free generators, their traces $2\cosh(\ell/2)$, the square
roots $\sqrt{T^2-4}$, and the starting point of the Fricke polygon. All
other computations are exact.
Not all random choices yield a valid Fricke polygon, we explain the constraints in Section~\ref{ssec:range} that are checked during the algorithm.

\subsection{Normalized system of generators of the Fuchsian group}\label{ssec:normalization}

To remove the conjugation ambiguity of the Fuchsian group defining a surface, a standard technique is to normalize a canonical system of generators by prescribing three of their fixed points. Since orientation-preserving isometries act simply transitively on ordered triples of boundary points with a given cyclic order, each point of $\mathcal{T}_g$ then determines a unique \emph{normalized system of generators} $(A_1, B_1, \dots, A_g, B_g)$~\cite[Prop.~2.23]{imayoshi2012introduction}. We fix the repelling and attracting fixed points of $B_g$ at $-1$ and $1$, and a fixed point of $A_g$ at $-i$.
This choice together with the group relation let us solve for $A_g$ and $B_g$ in closed form with Equation~\eqref{eq:AgBgDisk}.
The Fricke coordinates for the Teichmüller space are parameters to define the hyperbolic translations $A_i$ and $B_i$ for $i$ from 1 to $g-1$.

\subparagraph*{Free generators.} A hyperbolic isometry is determined by its two
fixed points and its translation length. We work in the upper half-plane,
where the fixed points are real. The Cayley map $z \mapsto \frac{z-i}{z+i}$ sends $-\cot(\theta/2)$ to the
point $e^{i\theta}$ of the unit circle. We draw the fixed points of the free
generators with $\theta$ uniform in $(0,\pi)$, that is, uniformly on the
upper half of the unit circle, which gives $\alpha, \omega \in (-\infty, 0)$,
and round them to rationals. For distinct $\alpha, \omega \in \mathbb{R}$
and $\ell > 0$, let $T$ be a rational approximation of $2\cosh(\ell/2)$ and
$s$ a rational approximation of $\sqrt{T^2-4}$. The isometry $A$ with
repelling fixed point $\alpha$, attracting fixed point $\omega$ and
translation length $\ell$ is then approximated by
\begin{equation}
\label{eq:iso_fixed_points}
M_A = \begin{pmatrix} a & b \\ c & d \end{pmatrix},\;
a = \frac{T*(\alpha-\omega) - s(\alpha+\omega)}{2(\alpha-\omega)},\;
b = \frac{\alpha\omega s}{\alpha-\omega},\;
c = \frac{-s}{\alpha-\omega},\;
d = \frac{1+bc}{a},
\end{equation}
where $d$ is solved from the other entries so that $M_A$ stays rational
without rescaling.

The Fricke coordinates are then
\[
(\alpha_{A_1}, \omega_{A_1},\ell_{A_1}, \alpha_{B_1}, \omega_{B_1},\ell_{B_1}, \dots)\in (\R^-\times \R^- \times \R^+_*)^{2g-2},
\]
which has dimension $6g-6$, the dimension of the Teichmüller space $\mathcal{T}_g$.

In our algorithm, to generate a rational matrix representation, we choose
rational $\alpha$ and $\omega$ and rational approximations $T > 2$ of
$2\cosh(\ell/2)$ and $s$ of $\sqrt{T^2-4}$.

\subparagraph*{Computing $A_g$ and $B_g$ via the group relation.} Let
$\begin{pmatrix} \gamma_a & \gamma_b \\ \gamma_c & \gamma_d \end{pmatrix}
= \prod_{i=1}^{g-1} [M_{A_i}, M_{B_i}]$. In the upper half-plane, the
normalization fixes $0$ and $\infty$ for $B_g$ and $1$ for $A_g$ (the points
$-1$, $1$ and $-i$ of the disk), and the group relation then gives
\begin{equation}\label{eq:AgBgDisk}
M_{B_g} = \begin{pmatrix} 1-\gamma_a & 0 \\ 0 & \gamma_d-1 \end{pmatrix},
\quad
M_{A_g} = \begin{pmatrix}
\gamma_b(\gamma_c+\gamma_d-1) & (1-\gamma_d)(\gamma_a+\gamma_b-1) \\
(1-\gamma_a)(\gamma_c+\gamma_d-1) & \gamma_c(\gamma_a+\gamma_b-1)
\end{pmatrix}.
\end{equation}
The entries are polynomials in those of the product of the first $g-1$
commutators, so rational free generators give rational matrix
representations of $A_g$ and $B_g$.

\subsection{Fricke polygon}\label{ssec:frickepolygon}

Following Keen's Fricke polygon~\cite{1966Keen}, a convex fundamental domain
with $4g$ sides is built from the intersection point $p$ of the axes of
$A_g$ and $B_g$ as follows. 
This intersection point is defined from the matrix $M_{A_g}$:

\begin{equation}\label{eq:startp}
p = i\sqrt{M_{A_g,12}/M_{A_g,21}},
\end{equation}
which exists exactly when $M_{A_g,12} M_{A_g,21} > 0$. It is irrational in general, so a rational
approximation is used.

The vertices of the Fricke polygon are computed in the upper half-plane in counterclockwise order, as follows. They are then mapped to
the Poincar\'e disk by the Cayley map $z \mapsto \frac{z-i}{z+i}$. This map is
rational, so the vertices keep rational coordinates.
\[
p_1=A_gB_g\,p,\quad p_2=A_g\,p,\quad p_3=p,\quad p_4=B_g\,p,
\]
and, writing $A_0=A_g$ and $B_0=B_g$, for $i=1,\dots,g-1$,
\[
p_{4i+1}=[B_{i-1},A_{i-1}]\,p_{4i-3},\;
p_{4i+2}=A_iB_i^{-1}A_i^{-1}\,p_{4i+1},\;
p_{4i+3}=B_i^{-1}A_i^{-1}\,p_{4i+1},\;
p_{4i+4}=A_i^{-1}\,p_{4i+1}.
\]
The group relation guarantees that the polygon closes: $[B_{g-1},A_{g-1}]\,p_{4g-3}=p_1$.

\subsection{The set of admissible Fricke coordinates}\label{ssec:range}

\begin{figure}[t]
\centering
\includegraphics[width=0.5\textwidth]{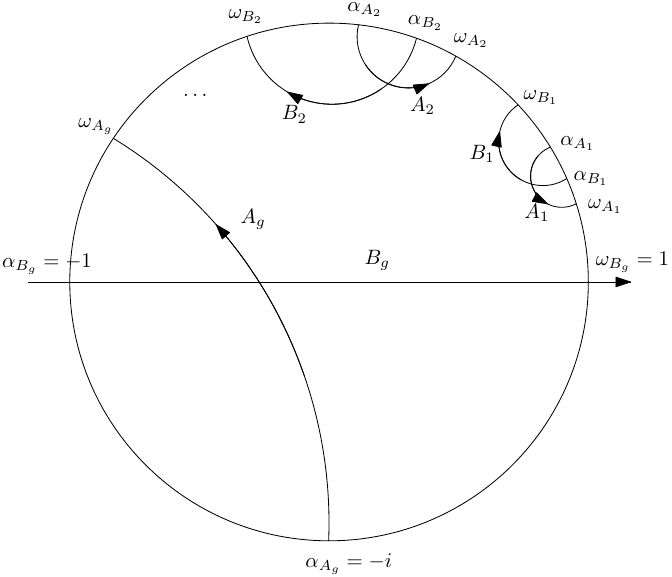}
\caption{Fricke generators in the Poincar\'e disk.}
\label{Fricke-genD}
\end{figure}

Not every list of Fricke coordinates gives a surface. The axes of $A_i$ and $B_i$ must cross, and the handles are arranged cyclically (see Figure~\ref{Fricke-genD}), this is translated by the inverse Cayley map to the real number line:
\[
\omega_{A_1} < \alpha_{B_1} < \alpha_{A_1} < \omega_{B_1} < \omega_{A_2} < \dots < \omega_{B_{g-1}}.
\]

The admissible translation lengths are harder to describe. A first constraint is that all commutators $[A_i,B_i]$ must be hyperbolic (checked with rational arithmetic by computing the squared trace $\tr^2$). In addition, $A_g$ and $B_g$ must be hyperbolic with crossing axes.

Eventually, the convexity of the polygon is then tested in the Klein model where the test is the same as in Euclidean plane because geodesics are straight line segments. The map from the Poincare disk to the Klein disk, $z \mapsto 2z/(1+|z|^2)$, is rational. Hence the vertices remain with rational coordinates. The convexity test reduces to the sign of an orientation determinant so it can be performed with exact rational arithmetic.

\begin{figure}[t]
\centering
\includegraphics[width=.8\textwidth]{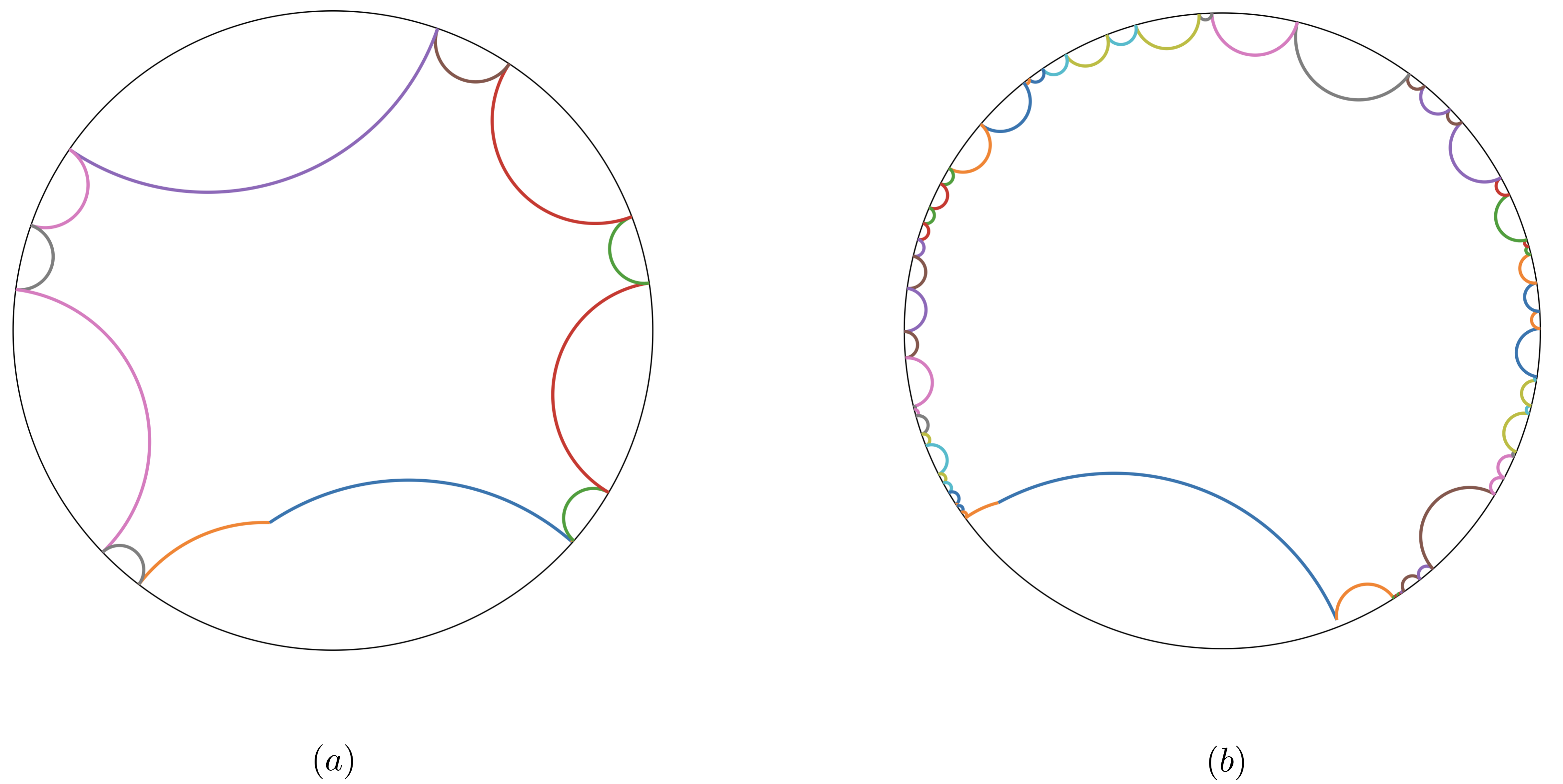}
\caption{(a) A surface with translation lengths in [2,32] surface and genus 4, (b) and genus 16}
\label{fig:surfaces}
\end{figure}

\section{Properties of the sampling}\label{sec:properties}

\subsection{A dense subset of Fricke coordinates involving only rational numbers}
We show that our sampling procedure is sound, in the sense that it prescribes a positive probability to obtaining a rational approximation guaranteed to sample every open set of compact subsets of Teichmüller space. 
Let $I\subset(0,\infty)$ be an open interval and let $U\subseteq\mathcal T_g$ be a neighborhood of a surface whose free generators all have translation lengths in $I$. 
\begin{proposition}\label{prop:rational_sampling}
If the sampling distribution has full support on $I$, then our construction
generates a surface in $U$ with positive probability
for sufficiently fine rational discretization depending only on $U$ and $I$.
\end{proposition}
\begin{proof}
By the Fricke parameterization, the generators of any 
marked surface can be approximated arbitrarily closely using rational parameters, while preserving the group relation exactly by~\eqref{eq:AgBgDisk}.
By~\cite[Thm.~5]{1966Keen}, the Fricke polygon constructed from the intersection of the axes
of the last generator pair is strictly convex. Figure~\ref{fig:surfaces} shows a Fricke polygon of genus~4 obtained this way. Strict convexity is preserved under sufficiently small
perturbations of the angles. The vertex-cycle angle sum remains
$2\pi$, since it varies continuously and is an integer multiple of $2\pi$ by the group relation. The resulting rational polygons hence define 
hyperbolic surfaces arbitrarily close to the original surface.
\end{proof}
As a result of Prop.\ref{prop:rational_sampling}, the surfaces represented by rational
Fricke polygons obtainable by our construction are
dense in $\mathcal T_g$. By expanding the interval of
sampled translation lengths, the accessible regions
exhaust Teichmüller space and, after projection to
moduli space, cover an arbitrarily large proportion
of its natural volume, the \emph{Weil--Petersson volume}. 

\subsection{The whole moduli space?}
The moduli space \(\mathcal{M}_g\) is not compact, and this non-compactness is what makes "sampling \(\mathcal{M}_g\)" ill-posed without a restriction. 
The standard restriction is to the \emph{thick part} \(\mathcal{M}_g^{\geq \varepsilon}\), the set of surfaces whose systole is at least \(\varepsilon\). 
By Mumford's compactness theorem~\cite{mumford1971}, \(\mathcal{M}_g^{\geq \varepsilon}\) is compact for every \(\varepsilon > 0\). 
The relevance of the thick part is quantitative. 
Mirzakhani showed that, with respect to the Weil--Petersson measure, the probability that a random surface has systole below \(\varepsilon\) satisfies \(\Pr(\ell_{\mathrm{sys}} < \varepsilon) \asymp \varepsilon^2\), uniformly in the genus~\cite{mirzakhani2013growth}. 
Therefore, for a fixed threshold \(\varepsilon\), the thin part of \(\mathcal{M}_g\) (the non compact region) has measure of order \(\varepsilon^2\), which is small when \(\varepsilon\) is small. 

The parameters of our construction have a direct geometric meaning: the translation length of the generators is the length of the closed geodesic obtained by freeing the homotopy class of the corresponding curve and forgetting the base point. 
The input parameters of the generators are therefore exactly the lengths of the curves of a canonical basis of the output surface. 
This is what connects the thick part to our construction. 
Buser and Seppälä show that a compact hyperbolic surface of genus \(g\) with homological systole at least \(\varepsilon\) admits a canonical homology basis all of whose curves \(\gamma\) satisfy \(\ell(\gamma) \leq (g-1)\bigl(105g + 4\arcsinh(4/\varepsilon)\bigr)\)~\cite{buser2002short}. 
Their hypothesis is stated in terms of the homological systole, but it is implied by the bound we impose: if the systole is at least \(\varepsilon\), then every non-separating closed geodesic has length at least \(\varepsilon\), so the homological systole is at least \(\varepsilon\) as well, and the bound applies. 
Combining the two observations, choosing translation lengths in the interval between \(\varepsilon\) and the Buser--Seppälä bound covers the entire thick part \(\mathcal{M}_g^{\geq \varepsilon}\). Which is to say, any surface in \(\mathcal{M}_g^{\geq \varepsilon}\) with rational coordinates can be found with our algorithm, however we can also generate surfaces outside this set. 

\subsection{Size of output polygons}\label{sec:sizeDelaunay}
We now turn to the size of the polygons produced by our construction. 
The relevant bound is due to Buser and Karcher~\cite[Proposition~2.1.5]{buserkarcher1981}, who show that any surface \(S\) admits a polygonal representation whose side lengths are bounded by twice \(\operatorname{diam}(S)\), together with the well-known bound \(\operatorname{diam}(S) \leq \frac{16\pi(g-1)}{\ell_{\mathrm{sys}}(S)}\) \cite{delecroix2026computing}.
On the thick part \(\mathcal{M}_g^{\geq \varepsilon}\), this yields fundamental polygons of size at most \(2\operatorname{diam}(S) \leq 32\pi(g-1)/\varepsilon\). 
For a fixed \(\varepsilon\), staying within this bound with our Delaunay operation would already validate the choice of the Delaunay triangulation as a tool for extracting a canonical fundamental domain: it would show that the domain we extract is of the same order as the best polygonal representation guaranteed by the theory.

Intuitively, on a flute-shaped surface of genus \(g\), the handles are strung along a long tube, and the diameter grows linearly in \(g\): a path joining the two ends of the tube must traverse a length proportional to the number of handles. 
On a bowl-shaped surface, the handles are arranged around a common center, and the diameter grows only logarithmically in \(g\): hyperbolic area grows exponentially in the radius, so fitting \(g\) handles around a center requires a radius of order \(\log g\). 
Observing how the generator behaves in practice may hint at which situation is the more probable one. 
A combinatorial argument suggests that there are far more ways to arrange \(g\) handles in a bowl than along a prescribed line, so the bowl should dominate.

An explicit argument comes from the theory of cubic graphs, via pants decompositions. 
A surface of genus \(g\) decomposes into \(2g-2\) pairs of pants, and the dual graph of this decomposition is a connected cubic graph on \(2g-2\) vertices. 
Now the diameter of a cubic graph on \(N\) vertices is \(\Theta(\log N)\) for a random graph~\cite{bollobas1982diameter}, and there exist explicit constructions with diameter \(1.413\lg N + O(1)\)~\cite{capalbo2003}. 
For a bounded systole, and choosing a Bers pants decomposition, the diameter of \(S\) is likely to be proportional to the combinatorial diameter of the dual graph. 
Indeed, traversing an edge of the dual graph costs around the length of the corresponding twist plus the width of a pair of pants, and both are bounded in terms of the systole and the Bers constant. It remains unclear, however, whether all combinatorial decompositions are equally likely in this context.

\section{Implementation}\label{sec:implementation}

Our implementation is written in C++ and uses the \textsc{CGAL} library; the source code, tests and experiment scripts are available at \url{https://www.dropbox.com/scl/fi/ifvhg6hu7c8tv38qe08rz/cgalfactory.zip?rlkey=fncmt0inpwkjqjskr1j0ewnpv&st=7vqkont9&dl=0}. 
Every geometric decision the program takes, whether a commutator is hyperbolic, whether the polygon closes, whether it is convex, is decided in exact rational arithmetic using the rational number type \texttt{CGAL::Gmpq}, which allows us to work with provably correct domains. 
Floating-point numbers enter in exactly two places, the generation of the
isometries (fixed points, traces and square roots) and the starting point
of the Fricke polygon, and are replaced by the simplest rational within a
relative tolerance, no approximation affects correctness, only which fundamental
domain is generated.

Algorithm~\ref{alg:Fricke} returns the \(4g\) vertices of the Fricke polygon with exact rational coordinates in the Poincaré disk as a \texttt{CGAL::Hyperbolic\_fundamental\_domain\_2}, the data structure provided by the \textsc{CGAL} package \emph{2D Triangulations on Hyperbolic Surfaces}~\cite{cgal:ddpt-thss-26b}. 
Underneath, this triangulation is represented as a \texttt{CGAL::Combinatorial\_map} of dimension~2 whose edges carry a complex-number attribute storing the cross ratio of the corresponding hyperbolic edge~\cite{cgal:d-cm-23b}, together with an anchor lifting one triangle to the Poincaré disk. 
The cross ratio is what the flip predicate reads: an edge is Delaunay-flippable exactly when the imaginary part of its cross ratio is positive. 
We use these data structures as provided by \textsc{CGAL} and do not modify them; our contribution is the generation of their input, not the representation itself.

The Delaunay triangulation is then computed with the method \texttt{make\_Delaunay} of \texttt{CGAL::Triangulation\_on\_hyperbolic\_surface\_2}, which repeatedly flips non-Delaunay edges of the triangulation initialized from the generated Fricke polygon until none remains. 
The result is a Delaunay triangulation whose combinatorial structure is canonical for the metric, and from which we read the longest edge length reported in the experiments.
The code is designed to extend the existing package: the generation method is meant to be added to the package's factory, so that surfaces produced by our construction become available through the same interface as the surfaces already provided by \textsc{CGAL}.

\section{Experiments}\label{sec:experiments}

We conduct experiments with the intended purpose of answering three questions raised in the introduction: how large the translation lengths must be for a draw to produce a valid domain, whether larger translation lengths change the surfaces obtained, and how the size of the domain produced by the Delaunay step grows with the genus.

\subsection{Setup}

All experiments were run on the \texttt{grappe} cluster of Grid'5000 in Nancy. 
Its nodes are Dell PowerEdge R640 servers, each with two Intel Xeon Gold 5218R (Cascade Lake-SP, x86-64) CPUs running at 2.10\,GHz, with 20 cores per CPU and 96\,GiB of memory. 
The nodes run Debian~13; the code was compiled with GCC~14.2.0 and uses
CGAL~6.1.

Each \emph{draw} runs Algorithm~\ref{alg:Fricke} once with a fresh random seed. Upon failure the algorithm did not try any further seeds in our experiments so that the results would be accurate representation of the structure.
A draw either fails, because the output does not pass one of the tests, or returns a valid domain.  For each draw we record whether it succeeded, the running time, the bit size of the domain, and the bit size needed to represent its vertices, defined as the largest number of bits in a numerator or denominator of a vertex coordinate; when the Delaunay step is run, we further record the number of flips and the length of the longest edge of the resulting one-vertex Delaunay triangulation.

We ran two experiments.
\begin{description}
  \item[Genus Sweep] For each genus \(g \in \{2,4,8,16,32,64\}\) and length \(L \in \{2,4,8,16,32\}\)\footnote{Length 2 failed at all genera.}, we ran $100$ draws to examine the robustness of the algorithm. The Delaunay step was not run. See Table \ref{tab:fixed-length} in the appendix. 
    \item[Delaunay Sweep] For each length in \([2,32]\) and each \(g \in \{2,3,\dots,32\}\), we ran \(100\) draws followed by the Delaunay step; the upper bound on the genus is due to the Delaunay step becoming prohibitively slow beyond \(g=32\). See Table \ref{tab:delaunay} in the appendix. We also run the same sweep for all genera in ranges $[2,4],[4,8],[8,16],[16,32],[32,64]$, for the largest genera and ranges, some draws did not finish due to excessive computation time (see Table~\ref{tab:delaunay-ranges}).

\end{description}

  Algorithm~\ref{alg:Fricke} is implemented in: 
  \[\texttt{include/CGAL/Fuchsian\_fundamental\_domain\_factory\_2.h} \]
  
  and run by \texttt{src/generate\_domains.cpp}, which with \texttt{--triangulate} also performs the Delaunay step and reports flips and longest edge.
Each domain can be checked independently with \texttt{src/verify.cpp}, whose ability to reject invalid domains is tested by 
\texttt{tests/negative\_tests.py}.
The Delaunay Sweep is run by \texttt{experiments/delaunay\_sweep.py}, and the Genus Sweep by \texttt{experiments/genus\_sweep.py}.

\subsection{Genus Sweep}

\begin{figure}[htb]
\centering
\begin{minipage}[t]{0.47\textwidth}
\centering
\includegraphics[width=\linewidth]{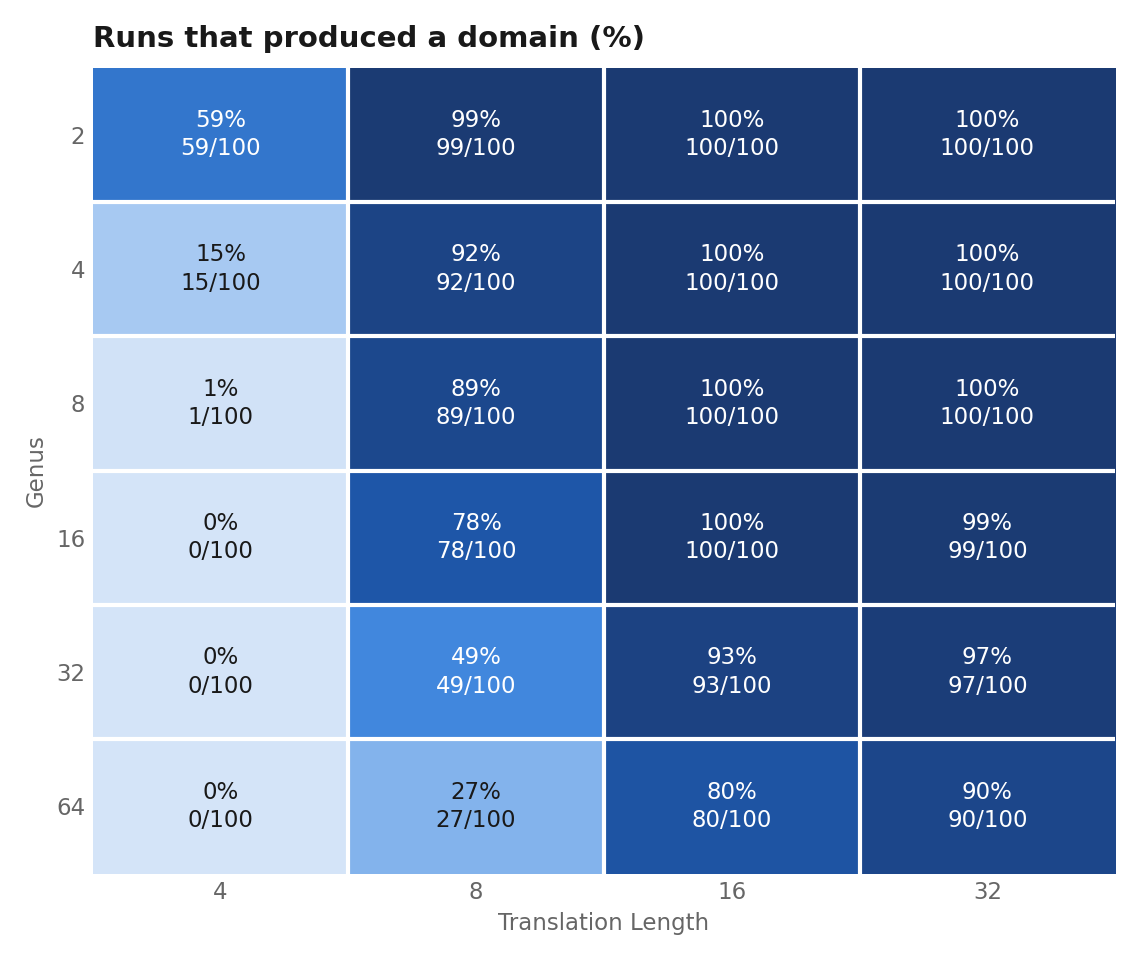}
\caption{Success rate with respect to genus and translation length for Genus Sweep.}
\label{fig:success}
\end{minipage}\hfill
\begin{minipage}[t]{0.47\textwidth}
\centering
\includegraphics[width=\linewidth]{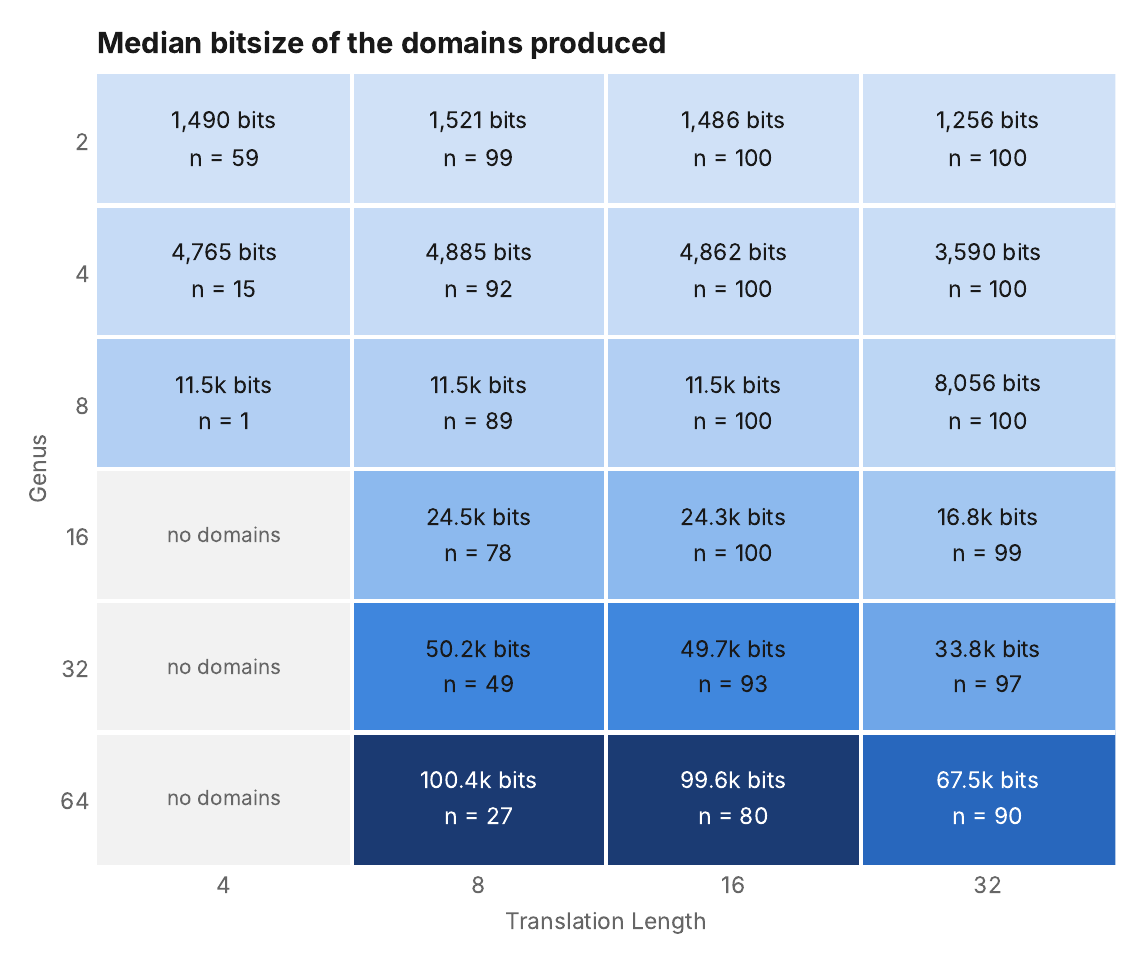}
\caption{Median bitsize (as the maximum amount of bits used to store the numerator or the denominator of a vertex coordinate) of the vertices of the Fricke polygon for Genus Sweep.}
\label{fig:bitsize}
\end{minipage}
\end{figure}

Figure~\ref{fig:success} reports the success rate of the generation procedure over the Genus Sweep, as a function of the fixed translation length and the genus. 
Two features stand out. 
First, the dependence on the translation length is sharply thresholded: for every genus, success rates jump from near zero at length \(4\) to approximately \(90\%\) or above at length \(16\), and reach approximatel \(100\%\) at length \(32\) for genus up to \(16\). 
Second, the threshold shifts with the genus. 
At genus \(2\), a length of \(8\) already succeeds in \(99\%\) of draws, whereas at genus \(64\) the same length succeeds only \(27\%\) of the time, and at genus \(64\) a length of \(16\) is needed to exceed or match \(80\%\). 

Figure~\ref{fig:bitsize} reports the median bit size of the vertices of the Fricke polygon as a function of genus and translation length. 
The bit size grows with the genus, as expected: a larger genus means more generators and more identifications, hence more arithmetic to perform before the polygon closes. 
Across translation lengths \(4\) to \(16\), the bit size is essentially stable, which is explained by the rational approximation at a fixed number of digits made when constructing the free generators.
The one exception is length \(32\), where the bit size drops noticeably below the values observed at the smaller lengths. 
At length \(32\), the rational approximation happens to land on values with shorter rational representations, which in turn yields vertices of smaller bit size. 
This is a rounding effect rather than a geometric one, and it does not affect the overall picture: the arithmetic cost is governed by the genus, not by the translation length, once the translation length is large enough for the construction to succeed.

\begin{figure}[htb]
\centering
\includegraphics[width=\textwidth]{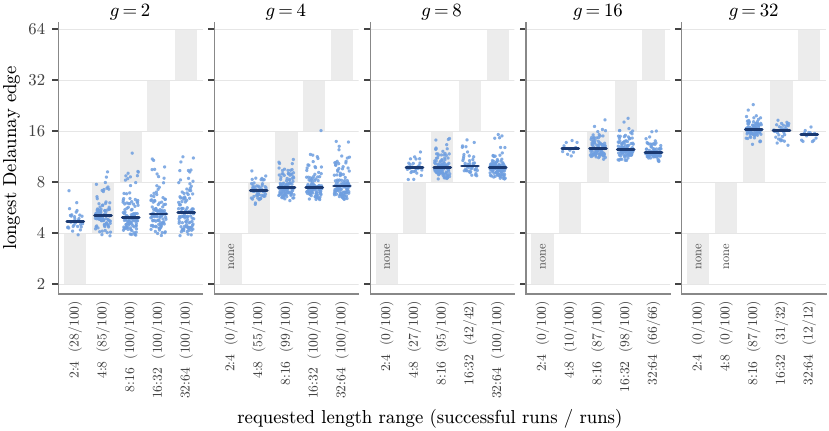}
\caption{Longest edge after Delaunay triangulation as a function of requested translation length range, for several genera. Parentheses give successful draws over total; groups at the smallest lengths rest on few samples. Note some lengths do not have 100 samples due to excessive computation times.}
\label{fig:edge-length-range}
\end{figure}

\subsection{Delaunay Sweep}

Figure~\ref{fig:edge-length-range} displays the length of the longest edge after the Delaunay triangulation, grouped by requested translation length range, for several genera. 
The median length is essentially flat across the requested length ranges within each genus: increasing the input translation length does not increase the length of the edges of the output. 
The Delaunay step therefore absorbs the extra input length, so that the size of the final domain is governed by the genus rather than by the parameters fed into the generator. 
This is a desirable property for a generator: once the translation length is large enough for the construction to succeed reliably, choosing it larger does not change the nature of the outputs. 
It also justifies not adding more length than necessary to the inputs, since doing so increases the computation time with no observable difference in the output.

\begin{figure}[htb]
\centering
\includegraphics[width=\textwidth]{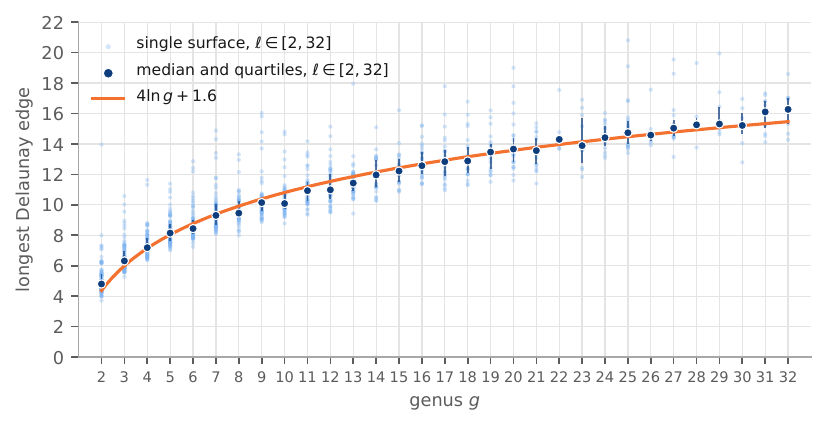}
\caption{Length of the longest edge of the Delaunay triangulation as a function of the genus. Light dots: the 1034 valid domains of the Delaunay Sweep, with translation lengths uniform in $[2,32]$; dark markers and bars: median and interquartile range per genus. Solid line: $4\ln g+1.6$. Only successful draws are shown; above $g = 14$ there are not many per genus.}
\label{fig:edge-genus}
\end{figure}

Figure~\ref{fig:edge-genus} displays the length of the longest edge after performing the Delaunay triangulation on the generated Fricke polygons. 
The median length grows logarithmically in the genus, confirming the theoretical analysis of Section~\ref{sec:sizeDelaunay}: a least-squares fit of the form \(a\log g + b\) gives \(a \approx 4\), so that the median longest edge is approximately \(4\log g\) over the range of genera we tested. 
It is interesting to notice that the constant is stable across the range of genera, which suggests that the logarithmic regime is not merely an asymptotic artefact but is already in force at the genus values we can compute.

A related logarithmic phenomenon appears in the study of random hyperbolic surfaces. Budzinski, Curien, and Petri \cite{budzinski2021diameter} proved that the diameter of random Bely\u{\i} surfaces obtained by gluing hyperbolic ideal triangles grows asymptotically as \(2\log n\), where \(n\) denotes the number of triangles. Since the genus is of the same order as \(n\), this corresponds to a diameter of order \(2\log g\). In our experiments, we observe a different but related phenomenon: the median length of the edges in the Delaunay triangulation of our one-vertex fundamental polygons is approximately \(4\log g\). In this setting, Delaunay edges correspond to loops based at the unique vertex, and their lengths are naturally bounded above by twice the diameter of the underlying surface. Thus, our observed scale is consistent with the geometric scale \(2\operatorname{diam}(S)\) suggested by the result of Budzinski, Curien, and Petri. The comparison is particularly striking given the fundamentally different nature of the two constructions: their work studies the intrinsic geometry of random surfaces obtained by gluing ideal hyperbolic triangles providing surfaces of random genera, whereas our approach directly constructs rational fundamental polygons of fixed genus with explicit algorithmic procedure. Despite these differences, both exhibit similar logarithmic geometric scales as the genus grows.

\newpage
\bibliography{biblio}

\newpage

\section{Appendix}
\begin{figure}[htb]
\centering
\includegraphics[width=\textwidth]{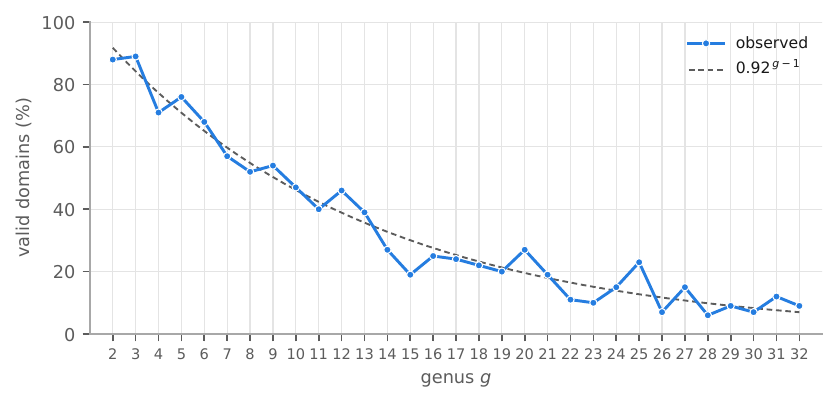}
\caption{Valid domains production rate on translation length [2,32] from the Delaunay sweep experiment.}
\label{fig:success-genus}
\end{figure}

\begin{figure}[htb]
\centering
\includegraphics[width=\textwidth]{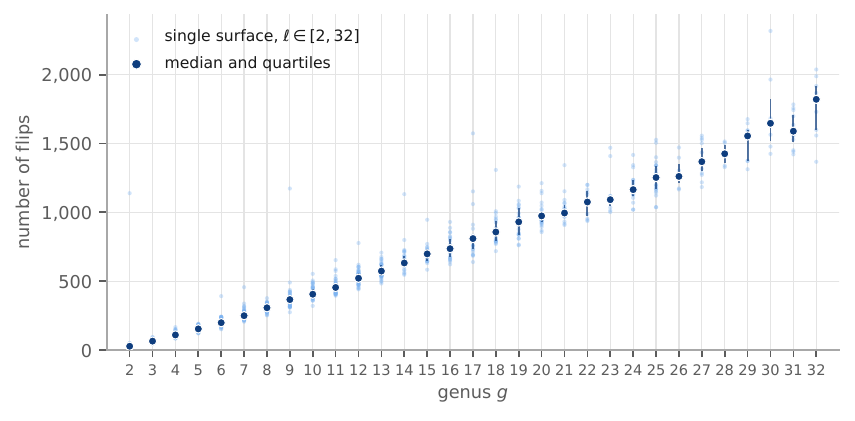}
\caption{Number of flips performed by the Delaunay flip algorithm as a function of the genus, for the 1034 valid domains of the Delaunay Sweep, with translation lengths uniform in $[2,32]$. Dark markers and bars: median and interquartile range per genus. Solid line: least-squares line $56.7\,g-148$ through the medians.}
\label{fig:flips-genus}
\end{figure}

\begin{table}[t]
  \centering
  \small
  \caption{Delaunay experiment with translation lengths drawn in the given range.
           Success counts successful runs out of all runs; time, bitsize, flips and longest edge
           are medians over the successful runs, max time is the slowest successful run.}
  \label{tab:delaunay-ranges}
  \vspace{0.5ex}
  \rowcolors{2}{gray!12}{white} 
  \begin{tabular}{r c r r r r r r}
    \hline
    $g$ & range & success & time (s) & max time (s) & bitsize & flips & longest edge \\
    \hline
    2 & $[2,4]$ & 28/100 & 0.099 & 0.186 & 1\,692 & 8 & 4.69 \\
     & $[4,8]$ & 85/100 & 0.135 & 0.252 & 1\,697 & 16 & 5.09 \\
     & $[8,16]$ & 100/100 & 0.194 & 2.02 & 1\,703 & 23 & 4.97 \\
     & $[16,32]$ & 100/100 & 0.288 & 1\,270 & 1\,672 & 30 & 5.18 \\
     & $[32,64]$ & 100/100 & 0.882 & 525 & 2\,134 & 38 & 5.30 \\
    4 & $[2,4]$ & 0/100 & -- & -- & -- & -- & -- \\
     & $[4,8]$ & 55/100 & 2.39 & 4.05 & 5\,180 & 73 & 7.11 \\
     & $[8,16]$ & 99/100 & 3.93 & 21.5 & 5\,162 & 96 & 7.44 \\
     & $[16,32]$ & 100/100 & 6.94 & 3\,896 & 5\,186 & 122 & 7.47 \\
     & $[32,64]$ & 100/100 & 27.6 & 48\,313 & 6\,800 & 148 & 7.58 \\
    8 & $[2,4]$ & 0/100 & -- & -- & -- & -- & -- \\
     & $[4,8]$ & 27/100 & 22.3 & 40.2 & 12\,043 & 231 & 9.73 \\
     & $[8,16]$ & 95/100 & 40.3 & 82.7 & 11\,966 & 284 & 9.72 \\
     & $[16,32]$ & 42/42 & 91.9 & 1\,294 & 11\,981 & 344 & 9.95 \\
     & $[32,64]$ & 100/100 & 295 & 3\,114 & 15\,519 & 390 & 9.69 \\
    16 & $[2,4]$ & 0/100 & -- & -- & -- & -- & -- \\
     & $[4,8]$ & 10/100 & 187 & 307 & 25\,296 & 610 & 12.56 \\
     & $[8,16]$ & 87/100 & 324 & 776 & 25\,356 & 673 & 12.58 \\
     & $[16,32]$ & 98/100 & 818 & 49\,949 & 25\,076 & 804 & 12.46 \\
     & $[32,64]$ & 66/66 & 2\,678 & 14\,204 & 33\,134 & 938 & 11.95 \\
    32 & $[2,4]$ & 0/100 & -- & -- & -- & -- & -- \\
     & $[4,8]$ & 0/100 & -- & -- & -- & -- & -- \\
     & $[8,16]$ & 87/100 & 2\,305 & 4\,399 & 51\,667 & 1\,526 & 16.42 \\
     & $[16,32]$ & 31/32 & 5\,355 & 74\,786 & 51\,474 & 1\,773 & 16.13 \\
     & $[32,64]$ & 12/12 & 20\,705 & 30\,899 & 67\,170 & 2\,033 & 15.25 \\
    \hline
  \end{tabular}
\end{table}

\begin{table}[t]
  \centering
  \small
  \caption{Delaunay experiment: translation lengths drawn in $[2,32]$, 100 seeds per genus.
           Time, bitsize, flips and edge are medians over the successful runs.}
  \label{tab:delaunay}
  \vspace{0.5ex}
  \rowcolors{2}{gray!12}{white} 
  \begin{tabular}{r r r r r r r}
    \hline
    $g$ & success & time (s) & max time (s) & bitsize & flips & longest edge \\
    \hline
    2 & 88\% & 0.26 & 4\,403 & 1\,638 & 27 & 4.80 \\
    3 & 89\% & 2.04 & 6.37 & 3\,457 & 64 & 6.32 \\
    4 & 71\% & 6.21 & 64.7 & 5\,206 & 109 & 7.19 \\
    5 & 76\% & 14.5 & 40.3 & 6\,830 & 153 & 8.15 \\
    6 & 68\% & 26.6 & 427 & 8\,505 & 198 & 8.44 \\
    7 & 57\% & 47.7 & 2\,453 & 10\,263 & 249 & 9.31 \\
    8 & 52\% & 74.1 & 241 & 11\,752 & 306 & 9.46 \\
    9 & 54\% & 109 & 76\,839 & 13\,416 & 366 & 10.15 \\
    10 & 47\% & 156 & 956 & 15\,384 & 405 & 10.09 \\
    11 & 40\% & 198 & 605 & 16\,858 & 454 & 10.93 \\
    12 & 46\% & 272 & 2\,809 & 18\,526 & 521 & 10.98 \\
    13 & 39\% & 327 & 2\,392 & 20\,273 & 573 & 11.43 \\
    14 & 27\% & 426 & 13\,252 & 21\,900 & 632 & 11.96 \\
    15 & 19\% & 531 & 2\,542 & 23\,790 & 698 & 12.22 \\
    16 & 25\% & 834 & 1\,313 & 25\,007 & 736 & 12.57 \\
    17 & 24\% & 790 & 80\,708 & 26\,816 & 810 & 12.84 \\
    18 & 22\% & 1\,006 & 5\,515 & 28\,437 & 857 & 12.88 \\
    19 & 20\% & 1\,141 & 2\,662 & 29\,986 & 930 & 13.47 \\
    20 & 27\% & 1\,472 & 2\,802 & 31\,886 & 974 & 13.66 \\
    21 & 19\% & 1\,446 & 3\,015 & 33\,237 & 995 & 13.56 \\
    22 & 11\% & 1\,568 & 3\,343 & 35\,275 & 1\,075 & 14.30 \\
    23 & 10\% & 1\,656 & 3\,137 & 36\,538 & 1\,092 & 13.89 \\
    24 & 15\% & 1\,950 & 3\,401 & 37\,759 & 1\,165 & 14.41 \\
    25 & 23\% & 2\,028 & 4\,787 & 40\,019 & 1\,253 & 14.73 \\
    26 & 7\% & 2\,884 & 3\,875 & 41\,282 & 1\,261 & 14.58 \\
    27 & 15\% & 2\,830 & 6\,410 & 43\,107 & 1\,368 & 15.04 \\
    28 & 6\% & 3\,222 & 9\,426 & 45\,446 & 1\,426 & 15.25 \\
    29 & 9\% & 4\,251 & 5\,308 & 46\,380 & 1\,555 & 15.31 \\
    30 & 7\% & 4\,948 & 6\,710 & 47\,804 & 1\,647 & 15.21 \\
    31 & 12\% & 4\,264 & 13\,777 & 49\,374 & 1\,590 & 16.10 \\
    32 & 9\% & 5\,825 & 14\,694 & 51\,545 & 1\,821 & 16.27 \\
    \hline
  \end{tabular}
\end{table}

\begin{table}[t]
  \centering
  \small
  \caption{Genus sweep experiment: generation without Delaunay flips: every translation length fixed to $L$, 100 seeds per genus and length. Time, bitsize and total bits are medians over the successful runs.}
  \label{tab:fixed-length}
  \vspace{0.5ex}
  \rowcolors{2}{gray!12}{white} 
  \begin{tabular}{r r r r r r}
    \hline
    $g$ & $L$ & success & time (s) & bitsize & total bits \\
    \hline
    2 & 4 & 59\% & 0.010 & 1\,490 & 31\,354 \\
     & 8 & 99\% & 0.010 & 1\,521 & 32\,047 \\
     & 16 & 100\% & 0.010 & 1\,486 & 31\,382 \\
     & 32 & 100\% & 0.019 & 1\,256 & 26\,717 \\
     \hline
    4 & 4 & 15\% & 0.090 & 4\,765 & 248\,516 \\
     & 8 & 92\% & 0.092 & 4\,885 & 254\,905 \\
     & 16 & 100\% & 0.091 & 4\,862 & 253\,285 \\
     & 32 & 100\% & 0.059 & 3\,590 & 185\,449 \\
     \hline
    8 & 4 & 1\% & 0.735 & 11\,524 & 1\,316\,547 \\
     & 8 & 89\% & 0.737 & 11\,512 & 1\,313\,876 \\
     & 16 & 100\% & 0.733 & 11\,462 & 1\,307\,687 \\
     & 32 & 100\% & 0.404 & 8\,056 & 902\,180 \\
     \hline
    16 & 4 & 0\% & -- & -- & -- \\
     & 8 & 78\% & 5.46 & 24\,496 & 5\,835\,468 \\
     & 16 & 100\% & 5.39 & 24\,316 & 5\,772\,998 \\
     & 32 & 99\% & 2.84 & 16\,827 & 3\,908\,262 \\
     \hline
    32 & 4 & 0\% & -- & -- & -- \\
     & 8 & 49\% & 37.9 & 50\,156 & 24\,337\,773 \\
     & 16 & 93\% & 37.3 & 49\,695 & 24\,040\,381 \\
     & 32 & 97\% & 18.6 & 33\,841 & 15\,931\,689 \\
     \hline
    64 & 4 & 0\% & -- & -- & -- \\
     & 8 & 27\% & 257 & 100\,383 & 98\,129\,203 \\
     & 16 & 80\% & 253 & 99\,577 & 97\,164\,499 \\
     & 32 & 90\% & 121 & 67\,469 & 63\,706\,217 \\
  \end{tabular}
\end{table}
\end{document}